\documentclass[reprint,prl,twocolumn,superscriptaddress,aps,longbibliography]{revtex4-2}
\usepackage[utf8]{inputenc}
\usepackage{graphicx}
\usepackage[colorlinks=true,citecolor=blue]{hyperref}
\usepackage{amsmath}
\usepackage{amssymb}
\usepackage{soul}
\usepackage{bm}
\usepackage{gensymb}
\usepackage{amsfonts,amssymb,amsbsy}
\usepackage{siunitx}
\usepackage{float}
\usepackage{physics}
\usepackage{booktabs}
\usepackage[percent]{overpic}
\usepackage{xcolor}

\newcommand{\RNum}[1]{\uppercase\expandafter{\romannumeral #1\relax}}

\usepackage{lineno}

\begin{document}

\title{Charge Density Wave Order Enhances Ising Superconductivity in Bilayer NbSe$_2$}

\author{Alessandro Orsini}
\email{alessandro.orsini@aalto.fi}
\affiliation{Aalto University, Department of Applied Physics, 02150 Aalto, Finland}

\author{Adolfo O. Fumega}
\email{adolfo.oterofumega@aalto.fi}
\affiliation{Aalto University, Department of Applied Physics, 02150 Aalto, Finland}

\begin{abstract}
In Ising superconductors, spin--orbit coupling and broken inversion symmetry lock the spins of the Cooper pairs out of plane, allowing two-dimensional superconductivity to survive in-plane magnetic fields far above the Pauli limit.
NbSe$_2$, a paradigmatic van der Waals Ising superconductor, also hosts a charge density wave (CDW) down to the
monolayer.
However, how the CDW affects the Ising protection has remained unexplored.
Here, using \textit{ab initio} derived low-energy models, we show that the CDW, which weakens the Ising protection in the monolayer by gapping spin-polarized states, enhances it in the bilayer by breaking inversion symmetry.
The undistorted 2H bilayer is centrosymmetric and nearly Pauli limited.
Different CDWs in the two layers restore spin-split bands, promoting an Ising protection that sustains
superconductivity up to the highest measured fields.
Beyond the usual competition between the two phases, our results establish charge order as a route to engineer Ising
superconductivity.
\end{abstract}

\maketitle

\begin{figure}[t]
    \centering
    \includegraphics[width=\linewidth]{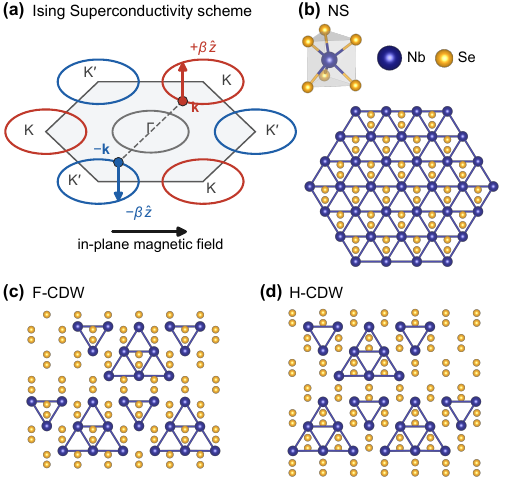}
    \caption{Ising superconductivity and CDW phases of monolayer NbSe$_2$. (a) Ising SOC: the Fermi pockets around $K$ and $K'$ carry opposite Ising fields $\pm\beta\hat z$, which lock the spins of the two electrons of a Cooper pair, at $\mathbf{k}$ and $-\mathbf{k}$, out of plane; the arrow indicates an in-plane magnetic field. (b) Undistorted 1H monolayer (NS): Nb (blue) in trigonal-prismatic coordination by Se (orange) (inset), and top view of the triangular Nb lattice with the Se pairs above and below it. (c) Filled (F-CDW) and (d) hollow (H-CDW) CDW reconstructions of the $3\times3$ cell, with the Nb clusters centered at a Se-capped site and at a hollow site of the Nb lattice, respectively.}
    \label{intro}
\end{figure}

Two-dimensional (2D) superconductors, integrated in van der Waals heterostructures, are promising building blocks for superconducting electronics and quantum technologies~\cite{Geim2013,Saito2017,Zheng2026}. 
In a monolayer without inversion symmetry, a strong spin--orbit coupling (SOC) acts as an effective Zeeman field perpendicular to the layer, the Ising SOC, which points in opposite directions at $\mathbf{k}$ and $-\mathbf{k}$~\cite{Xiao2012,Zhou2016} (Fig.~\ref{intro}(a)). The spins of a Cooper pair are thus locked out of plane in opposite directions, and an in-plane magnetic field must compete with this spin splitting rather than with the much smaller superconducting gap. Superconductivity then survives in-plane fields far above the Pauli limit ~\cite{Clogston1962,Chandrasekhar1962}, a behavior known as Ising superconductivity~\cite{Lu2015,Saito2016,Xi2016,delaBarrera2018}. NbSe$_2$ is a paradigmatic Ising superconductor~\cite{Xi2016,Xing2017,Sohn2018,Kuzmanovic2022} and a key component of van der Waals superconducting devices~\cite{Yabuki2016,Kezilebieke2020,Antony2021,Bauriedl2022}. It superconducts without gating down to the monolayer~\cite{Frindt1972,Cao2015,Xi2015,Xing2017}, where the in-plane critical field exceeds the Pauli limit about sixfold~\cite{Xi2016}. In the 1H monolayer (Fig.~\ref{intro}(b)), the Nb $d$ orbitals carry a strong SOC, and their trigonal-prismatic coordination breaks inversion symmetry but preserves the horizontal mirror plane, keeping the Ising field out of plane. The Ising protection is thus set by the symmetry of the crystal, and it weakens in thicker films~\cite{Xi2016,delaBarrera2018,Liu2017}. In the 2H stacking, consecutive layers carry opposite Ising fields, so films with an even number of layers recover the inversion center and spin-degenerate bands, with the spin polarization locked to each layer~\cite{Zhang2014,Bawden2016,Fischer2023}. Recovering the protection beyond the monolayer has been pursued through noncentrosymmetric stacking~\cite{Samuely_2026,Li2026}, intercalation~\cite{Devarakonda2020,Samuely2021,Zhang2022} and electrostatic gating~\cite{Zheliuk2019}. More recently, non-relativistic spin splittings have opened a different route~\cite{Smejkal2022a,Mazin2025}: in $p$-wave magnets, an odd-parity spin splitting set by the symmetry of the magnetic order, rather than of the crystal, protects the Cooper pairs~\cite{Sun2025,Khodas2026}.

Layered transition-metal dichalcogenides can host other collective orders, most notably charge density waves (CDWs), in which the electronic density and the lattice are periodically modulated~\cite{Wilson1975}. In 2D materials, CDWs interplay with other collective orders: they can quench~\cite{Fumega2019} or promote~\cite{Fumega2020} ferromagnetism and coexist or compete with correlated and superconducting phases~\cite{Morosan2006,Phillips2024}. Their pattern can also be tuned by strain and by the environment~\cite{Fumega2023VSe2,Dreher2021}. In NbSe$_2$, a $3\times3$ CDW coexists with superconductivity from the bulk~\cite{Wilson1975,Borisenko2009,Weber2011} down to the monolayer~\cite{Calandra2009,Xi2015,Ugeda2016,Bianco2020}. 
Two nearly degenerate CDW structures compete~\cite{Gye2019,SilvaGuillen2016,Guster2019,Cheung2024,Rivano2026}: the Nb atoms contract into clusters centered either at a Se-capped site or at a hollow site, giving the filled (F-CDW) and hollow (H-CDW) CDWs (Fig.~\ref{intro}(c),(d)). Superconductivity and CDW order are usually regarded as competitors, since the CDW gaps part of the Fermi surface and lowers the density of states at the Fermi level~\cite{Lian2018,Cho2018,Ha2026}. Upon thinning, the superconducting critical temperature $T_c$ of NbSe$_2$ drops from about 7~K in the bulk to about 3~K in the monolayer~\cite{Frindt1972,Staley2009,Cao2015,Xi2015}, while the CDW persists and has been reported to strengthen~\cite{Calandra2009,Xi2015,Ha2026}. A CDW, however, does more than gap the Fermi surface. It modulates the superconducting gap in momentum and real space~\cite{Kiss2007,Liu2021,Sanna2022}, and it lowers the symmetry of the crystal, the very property that controls the Ising protection. Yet Ising superconductivity in NbSe$_2$ has been described mostly for the undistorted lattice~\cite{Xi2016,Zhou2016,Ilic2017,Wickramaratne2020,Engstrom2025}, and how the symmetry of the CDW affects the Ising protection has remained unexplored.

Here, we show that CDW order enhances Ising superconductivity in bilayer NbSe$_2$ through the inversion-symmetry breaking it introduces. We solve the superconducting state of \textit{ab initio} derived low-energy models for the monolayer and the bilayer, the simplest films with an odd and an even number of layers. In the monolayer, which already lacks inversion symmetry, the CDW gaps spin-polarized states and weakens the Ising protection. The protection measured in bilayers has been attributed mainly to the Ising SOC of the individual layers~\cite{Xi2016}, yet we find the undistorted bilayer to be nearly Pauli limited. The CDW supplies the missing protection: different CDWs in the two layers break inversion symmetry, restore spin-split bands and sustain superconductivity up to the highest measured fields. Charge order, usually regarded as a competitor of superconductivity, thus provides a route to engineer Ising superconductivity.


We start from the monolayer as the representative case for an odd number of layers of NbSe$_2$, whose crystal already lacks inversion symmetry. We relax the undistorted structure without CDW, which we refer to as the normal state (NS), and the two CDW structures in a $3\times3$ cell with density-functional theory (DFT; Sec.~S1 of the Supplemental Material, SM). Both CDWs lower the energy of the NS, by 4.0 (F-CDW) and 4.6~meV per formula unit (H-CDW), through small Nb displacements, below 0.09~\AA{}, that contract the shortest Nb--Nb bonds by 3--4\%. The H-CDW is thus the ground state, in agreement with previous DFT calculations~\cite{Lian2018}. 
A single half-filled Nb $d$ band crosses the Fermi level, forming a $d_{z^2}$-like pocket around $\Gamma$ and $d_{x^2-y^2}\pm i\,d_{xy}$ pockets around $K$ and $K'$ (SM Fig.~S1). This orbital character sets the Ising splitting: the $K$-pocket states carry an orbital moment $L_z = \pm2\hbar$, opposite at $K$ and $K'$, which couples to the spin through the atomic SOC of Nb, whereas the $d_{z^2}$ states at $\Gamma$ carry none~\cite{Xiao2012,Xi2016}. SOC therefore splits the band into branches of opposite $\langle S_z\rangle$, by $2\beta = 154$~meV at $K$ (SM Fig.~S4(a)) but only weakly on the $\Gamma$ pocket. The splitting vanishes along $\Gamma$--$M$, which lies in a vertical mirror plane that reverses $S_z$, so the Ising protection resides on the $K$ pockets.

\begin{figure*}[t]
    \centering
    \includegraphics[width=\textwidth]{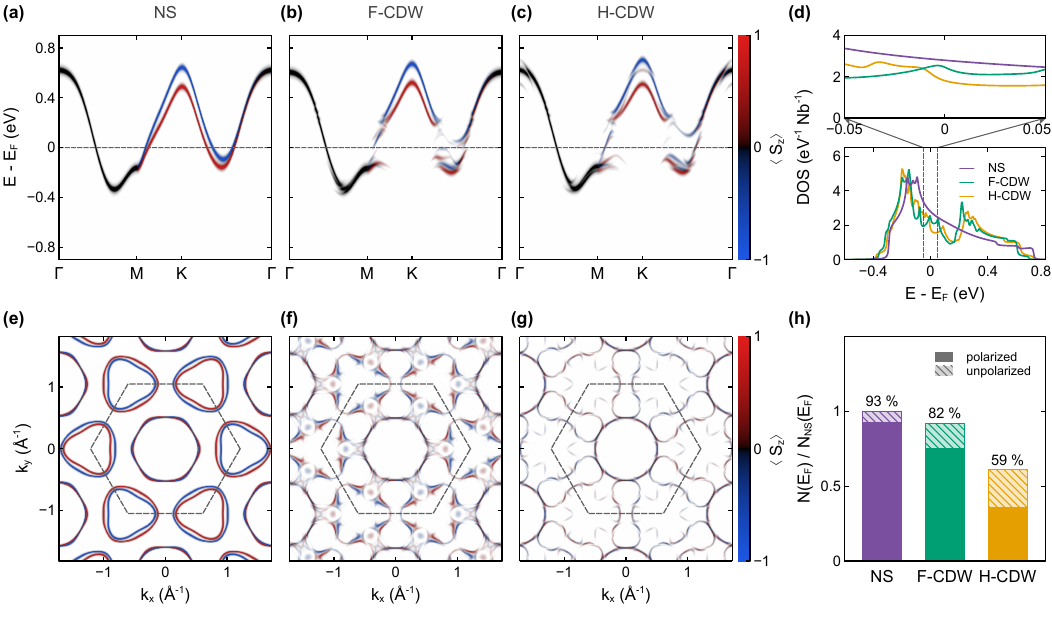}
    \caption{Electronic structure of monolayer NbSe$_2$ from the \textit{ab initio} derived models with Ising SOC. (a) Bands of the NS, color $\langle S_z\rangle$; (b), (c) unfolded bands of the F-CDW and H-CDW, color $\langle S_z\rangle$; (d) DOS of the three cells; (e) Fermi surface of the NS and (f), (g) unfolded Fermi surfaces of the F-CDW and H-CDW; (h) spin-polarized and unpolarized states at $E_F$ in the whole Brillouin zone, normalized to the NS.}
    \label{bands_mono}
\end{figure*}

To follow how the CDW reshapes these bands, we derive low-energy models from the DFT calculations. For each cell, we construct maximally localized Wannier functions from the DFT bands without SOC~\cite{Marzari1997,Souza2001,Pizzi2020}, one per formula unit, which span the half-filled Nb $d$ band. As required by the symmetry of this obstructed atomic band~\cite{Yu2026}, their centers sit not on the Nb atoms but at the hollow sites of the Nb lattice. They form a triangular lattice, which the CDW distorts into inequivalent sites (SM Fig.~S3). On this lattice we add the Ising SOC,
\begin{equation}
    H_0 = \sum_{ij,\sigma} t_{ij}\, c^\dagger_{i\sigma} c_{j\sigma}
    + i\lambda_{\rm I}\sum_{\langle ij\rangle}\nu_{ij}\, c^\dagger_{i}\sigma_z c_{j},
    \label{eq:H0}
\end{equation}
where $i$, $j$ label the Wannier centers, $t_{ij}$ are the hoppings and on-site energies of the Wannier Hamiltonian, $c_i = (c_{i\uparrow}, c_{i\downarrow})^{T}$, and $\sigma_z$ is a Pauli matrix. The Ising term acts on the nearest-neighbor bonds, with $\nu_{ij} = \pm 1$ set by the bond orientation, and gives the out-of-plane field $\beta(\mathbf{k})\hat{z}$ of the 1H layer. With $\lambda_{\rm I} = 77$~meV, $H_0$ reproduces the DFT bands with SOC of the NS, including the splitting at $K$ (154~meV, SM Fig.~S4). We use the same $\lambda_{\rm I}$ in all cells, so the CDW enters $H_0$ only through the Wannier hoppings, and any change in the Ising protection follows from how it reshapes the Fermi surface.

Figure~\ref{bands_mono} shows this reshaping. In the NS, each $K$ pocket splits into two contours of opposite spin (Fig.~\ref{bands_mono}(a),(e)). Both CDWs open gaps in the unfolded bands~\cite{Ku2010,Popescu2012} near the Fermi level, mainly around $K$ (Fig.~\ref{bands_mono}(b),(c)). These partial gaps break the $K$ pockets into disconnected arcs and leave the $\Gamma$ pocket almost intact (Fig.~\ref{bands_mono}(f),(g)), as in the CDW pseudogap that ARPES resolves on the $K$ pockets of bulk NbSe$_2$~\cite{Borisenko2009}. The CDW thus acts on the very states that carry the Ising protection. The density of states (DOS) at $E_F$ decreases by 7\% in the F-CDW and by 39\% in the H-CDW (Fig.~\ref{bands_mono}(d),(h)). Furthermore, we count spin-polarized states at $E_F$ (SM Sec.~S4). Their fraction drops from 93\% in the NS to 82\% in the F-CDW and 59\% in the H-CDW (Fig.~\ref{bands_mono}(h)). These fractions anticipate how each phase will respond to an in-plane field.

\begin{figure}[t]
    \centering
    \includegraphics[width=\linewidth]{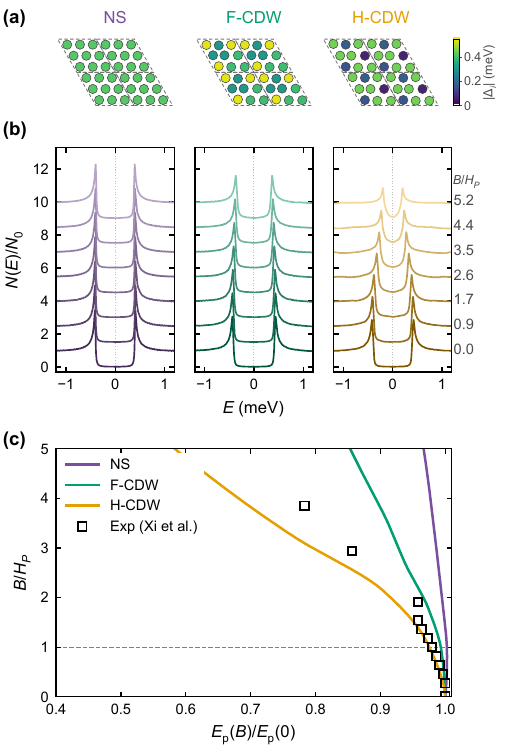}
    \caption{Monolayer NbSe$_2$ in an in-plane magnetic field. (a) Modulus of the order parameter, $|\Delta_i|$, at $B = 0$ on the Wannier centers of the NS, F-CDW and H-CDW cells; four $3\times3$ cells are shown (dashed lines). (b) DOS of the superconducting state of the NS, F-CDW and H-CDW cells for increasing fields, normalized to its value $N_0$ outside the gap and offset for clarity. The labels give $B/H_P$ of the NS; the F-CDW and the H-CDW, with a lower $\Delta_0$, are at the same fields, 2\% and 23\% higher in units of their own $H_P$. (c) Field in units of $H_P$ versus the energy of the coherence peaks, $E_{\rm p}(B)/E_{\rm p}(0)$, for the three models, compared with the critical fields $H_{c2}/H_P$ versus $T_c/T_{c0}$ measured by Xi \textit{et al.}~\cite{Xi2016}. The dashed line marks the Pauli limit.}
    \label{model_mono}
\end{figure}

\begin{figure*}[t]
    \centering
    \includegraphics[width=\textwidth]{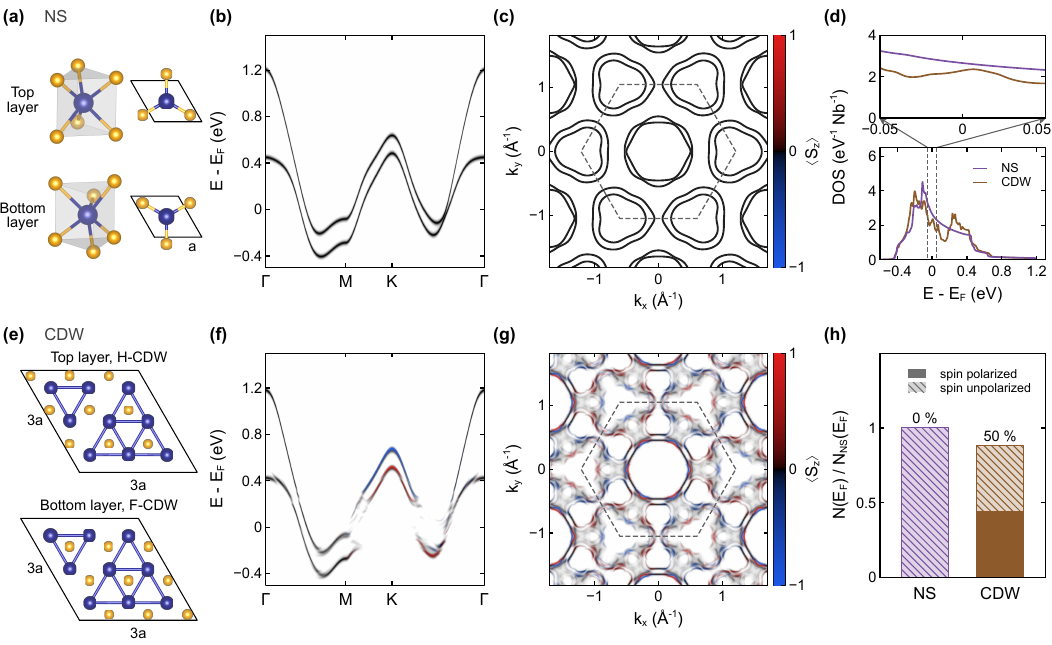}
    \caption{Electronic structure of bilayer NbSe$_2$ from the Wannier models with Ising SOC. (a) NS bilayer with the 2H stacking: trigonal prism of each layer, rotated by $180^\circ$ from one layer to the other, and top view of the $1\times1$ cell (Nb blue, Se orange). (b) Bands and (c) Fermi surface of the NS bilayer; every band is spin degenerate, with the two opposite spins on top of each other, so that their $\langle S_z\rangle$ cancels. (d) DOS of the NS and CDW bilayers, with a zoom around $E_F$. (e) CDW bilayer: top view of the $3\times3$ cell of each layer, with the H-CDW in the top and the F-CDW in the bottom layer; sticks mark the contracted Nb--Nb bonds. (f) Unfolded bands and (g) unfolded Fermi surface of the CDW bilayer, colored by $\langle S_z\rangle$. In (c) and (g) the dashed hexagon is the Brillouin zone of the $1\times1$ cell. (h) DOS at $E_F$, normalized to the NS bilayer, divided into spin-polarized (solid) and unpolarized (hatched) states; the labels give the polarized fraction.}
    \label{bands_bilayer}
\end{figure*}

To analyze superconductivity in an in-plane field, we add to $H_0$ the Zeeman coupling to a field $B$ along $x$ and an attractive on-site interaction ($U<0$),
\begin{equation}
    H = H_0 + \mu_B B\sum_{i} c^\dagger_{i}\sigma_x c_{i} + U\sum_{i} n_{i\uparrow} n_{i\downarrow}.
    \label{eq:H}
\end{equation}
We decouple the interaction in mean field, with a site-dependent order parameter $\Delta_i = U\langle c_{i\downarrow}c_{i\uparrow}\rangle$, and solve the Bogoliubov--de Gennes equations self-consistently for increasing fields (SM Sec.~S6). 
In each phase, we choose $U$ so that the spectral gap at $B = 0$, read from the coherence peaks of the DOS as in tunneling experiments, is close to the 0.4~meV measured in monolayer NbSe$_2$~\cite{Wan2022}. We give the field in units of the Pauli limit of each phase, $\mu_B H_P = \Delta_0/\sqrt{2}$~\cite{Clogston1962,Chandrasekhar1962}, where $\Delta$ is the site average of $|\Delta_i|$ and $\Delta_0$ its value at $B = 0$ (SM).

Although $U$ is the same on every site, the CDW modulates the order parameter (Fig.~\ref{model_mono}(a)). At $B = 0$, $|\Delta_i|$ is uniform in the NS, whose sites are all equivalent. It varies between 0.29 and 0.52~meV in the F-CDW, and in the H-CDW it drops from 0.43~meV at six of the nine centers to 0.05--0.16~meV at the other three. The modulation follows the local DOS at $E_F$: pairing is weakest where the CDW removes most states from the Fermi level. In bulk 2H-NbSe$_2$, a Cooper-pair density modulated with the CDW has been resolved by scanned Josephson tunneling microscopy~\cite{Liu2021}. The DOS nevertheless shows a single gap (Fig.~\ref{model_mono}(b)), since the Cooper pairs extend over many CDW periods and average the modulation.

All three cells remain superconducting far above $H_P$ (Fig.~\ref{model_mono}(b)), and their protection follows the spin-polarized states at $E_F$ (Fig.~\ref{bands_mono}(h)).
The NS keeps an almost unchanged gap up to $5\,H_P$. The CDWs reduce it in the order of their unpolarized states: slightly in the F-CDW, and strongly in the H-CDW, where the coherence peaks move inward and the gap fills in at the highest fields. States without spin splitting are protected only up to the Pauli limit, so the more of them the CDW leaves at $E_F$, the faster $\Delta$ decreases with the field.

Figure~\ref{model_mono}(c) compares the models with the critical fields measured in monolayer NbSe$_2$ by Xi \textit{et al.}~\cite{Xi2016}, who report the critical field $H_{c2}$ at each transition temperature $T_c$ in units of the BCS Pauli limit, $\mu_0 H_P \approx 1.84\,T_{c0}$ (in Tesla for $T_{c0}$ in Kelvin). This value corresponds to the definition used for the model, $\mu_B H_P = \Delta_0/\sqrt{2}$, with the BCS gap $\Delta_0 = 1.76\,k_B T_{c0}$. 
Since the gap is proportional to $T_c$ in BCS theory, we compare the measured $T_c/T_{c0}$ with the zero-temperature ratio $E_{\rm p}(B)/E_{\rm p}(0)$ at the same field in units of $H_P$, where $E_{\rm p}$ is the energy of the coherence peaks (SM Sec.~S7). The NS and F-CDW models overestimate the protection, whereas the H-CDW, the ground state, follows the data up to about $3\,H_P$ and falls below the highest measured field. In the monolayer, the CDW therefore weakens the Ising protection, and including it brings the model close to experiment.


We now turn to the bilayer, the representative case for an even number of layers. In the NS bilayer, with the 2H stacking of the bulk, the top layer is the bottom one rotated by $180^\circ$ (Fig.~\ref{bands_bilayer}(a)). An inversion center thus lies midway between the layers, which carry opposite Ising fields, and together with time reversal it makes every band spin degenerate. To find the CDW of the bilayer, we relax a $3\times3$ bilayer starting from random Nb displacements (SM Sec.~S1). The two layers develop different CDWs, the F-CDW in the bottom layer and the H-CDW in the top one (Fig.~\ref{bands_bilayer}(e)), each with its monolayer pattern. This CDW lowers the energy of the NS bilayer by 3.1~meV per formula unit and leaves the interlayer Nb--Nb distance almost unchanged (6.18 vs 6.17~\AA). The coexistence of the two CDWs is consistent with their near degeneracy, which also lets them coexist as domains at the surface of bulk 2H-NbSe$_2$~\cite{Gye2019} and in twisted bilayers~\cite{Cheung2024}. Since no symmetry can exchange layers with different CDWs, the CDW bilayer lacks inversion symmetry, whatever the registry of the two patterns. The CDW leaves the Ising SOC of each layer unchanged; what it changes is the symmetry.

As for the monolayer, we construct Wannier Hamiltonians for both bilayers, which now include the hoppings between the layers. The Ising term of Eq.~(\ref{eq:H0}) keeps the same $\lambda_{\rm I}$, with opposite sign in the two layers, and nothing is refitted (SM Sec.~S3). In the NS bilayer, the interlayer hopping $t_\perp(\mathbf{k})$ splits the half-filled band into two spin-degenerate bands, $\varepsilon(\mathbf{k}) \pm \sqrt{\beta^2 + t_\perp^2}$ (Fig.~\ref{bands_bilayer}(b)). The splitting reaches 0.75~eV at $\Gamma$, where the band has $d_{z^2}$ character, whereas $t_\perp$ vanishes at $K$ by symmetry (SM Figs.~S2 and S5). On the Fermi contours, however, $t_\perp$ competes with $\beta$ (SM Sec.~S5 and Fig.~S6). On the side of the $K$ pockets facing $M$, $t_\perp$ reaches 90--100~meV, two to five times $\beta$. On the side facing $\Gamma$ the two are comparable, and on the $\Gamma$ pocket, where $\beta$ is weak, $t_\perp$ dominates. Each Kramers pair thus spreads over both layers on most of the Fermi surface, and an in-plane field, which couples opposite spins within each layer, splits it. Spin--layer locking, invoked to explain the protection measured in NbSe$_2$ bilayers~\cite{Xi2016}, requires $t_\perp \ll \beta$, a limit that the NS bilayer reaches only near isolated points of its Fermi surface.

\begin{figure}[!t]
    \centering
    \includegraphics[width=\linewidth]{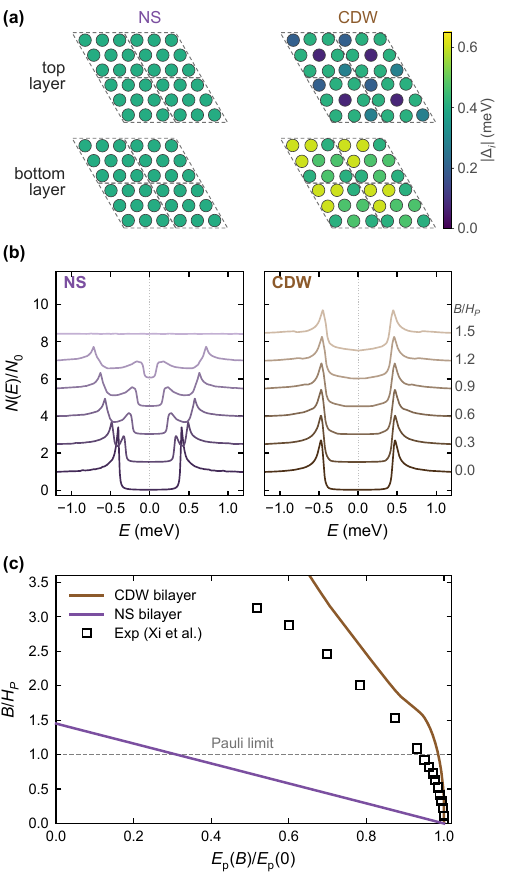}
    \caption{Bilayer NbSe$_2$ in an in-plane magnetic field. (a) $|\Delta_i|$ at $B = 0$ on the Wannier centers of the top and bottom layers of the NS (left) and CDW (right) bilayers, drawn on four $3\times3$ cells (dashed lines). In the CDW bilayer, the top layer has the H-CDW and the bottom one the F-CDW. (b) DOS of the superconducting state of the NS and CDW bilayers for $B/H_P = 0$ to 1.5 in steps of 0.3, normalized to its value $N_0$ outside the gap and offset for clarity; $H_P$ is the Pauli limit of each bilayer. The coherence peaks split in the NS bilayer but not in the CDW bilayer. (c) Field in units of $H_P$ versus $E_{\rm p}(B)/E_{\rm p}(0)$ for both bilayers, taking the inner peaks in the NS bilayer, compared with the critical fields $H_{c2}/H_P$ versus $T_c/T_{c0}$ measured in bilayers by Xi \textit{et al.}~\cite{Xi2016}. The dashed line marks the Pauli limit.}
    \label{model_bilayer}
\end{figure}

The CDW lifts the spin degeneracy. Without inversion, the two states of each Kramers pair separate in energy, and the bands around $K$ and $K'$ split again into branches of opposite spin (Fig.~\ref{bands_bilayer}(f),(g)). As in the monolayer, the CDW also gaps parts of the Fermi surface and lowers the DOS at $E_F$, by 12\% (Fig.~\ref{bands_bilayer}(d),(h)), which by itself would weaken superconductivity. The spin-polarized states, instead, change in the opposite way to the monolayer. None of the states at $E_F$ is spin polarized in the NS bilayer, as required by inversion, whereas half of them are in the CDW bilayer (Fig.~\ref{bands_bilayer}(h); SM Sec.~S4). In the bilayer, the CDW thus removes states at $E_F$ but restores the spin splitting that the 2H stacking cancels.

We add to both bilayer models the Zeeman and pairing terms of Eq.~(\ref{eq:H}), with $U$ giving coherence peaks at  0.4~meV at $B = 0$, close to the monolayer gap (SM). In the NS bilayer, $|\Delta_i|$ is uniform and equal in the two layers, whereas in the CDW bilayer each layer keeps the modulation of its own CDW (Fig.~\ref{model_bilayer}(a)). Pairing is stronger in the F-CDW layer (0.41--0.60~meV) than in the H-CDW layer (0.07--0.41~meV), so the superconducting state inherits the broken inversion symmetry of the CDW. The interlayer hopping, much larger than $\Delta$, still binds the two layers into one condensate with a single gap.
The two bilayers respond to an in-plane field in opposite ways (Fig.~\ref{model_bilayer}(b)). In the NS bilayer, $\Delta$ stays at $\Delta_0$, but the coherence peaks split: the outer ones move to $\pm(\Delta_0 + \mu_B B)$ and the inner ones towards zero energy, and the spectral gap closes as $\Delta_0 - \mu_B B$, as in a superconductor without SOC. Superconductivity collapses at $1.5\,H_P$, close to $\sqrt{2}\,H_P$, where the Zeeman energy reaches $\Delta_0$. Since our field sweep follows the superconducting state as long as it remains a self-consistent solution, this collapse is an upper bound: for such a superconductor, the thermodynamic transition occurs already at $H_P$~\cite{Clogston1962}. The NS bilayer is thus nearly Pauli limited. In the CDW bilayer, instead, the coherence peaks do not split, and $\Delta$ decreases smoothly, to $0.71\,\Delta_0$ at $3.1\,H_P$. Above about $1.5\,H_P$ it becomes gapless, but only a few percent of its states lie inside the gap and the coherence peaks survive (Fig.~\ref{model_bilayer}(b)). The spin-split states, protected as in the monolayer, sustain the pairing, while the unpolarized ones depair.

Figure~\ref{model_bilayer}(c) compares both bilayers with the critical fields measured in NbSe$_2$ bilayers by Xi \textit{et al.}~\cite{Xi2016}, converted as for the monolayer. For the NS bilayer, whose $\Delta$ stays at $\Delta_0$ until it collapses(SM Sec.~S7). The NS bilayer collapses at half the highest measured field, $3.1\,H_P$. The CDW bilayer remains superconducting up to this field but overestimates the protection, with $\Delta = 0.71\,\Delta_0$ against a measured $T_c/T_{c0} \approx 0.5$. This residual is consistent with the orbital effect of the in-plane field, which our 2D model omits and which grows with the thickness of the film~\cite{Tinkham1963,Klemm1975,Xi2016,Wan2023}. With the interlayer coupling obtained from first principles, the Ising SOC of the individual layers leaves the bilayer nearly Pauli limited, and the CDW supplies the missing protection by breaking inversion symmetry. The inequivalent CDWs act much like a built-in displacement field, which also breaks the inversion symmetry of 2H bilayers and has been predicted to tune their critical field~\cite{Engstrom2026}. In the bilayer, the CDW therefore plays the opposite role to the monolayer: there it gaps spin-polarized states and weakens the protection; here it restores the spin splitting and brings the protection to the measured level.

We have shown, using \textit{ab initio} derived low-energy models, that the CDW plays opposite roles for Ising superconductivity in mono- and bilayer NbSe$_2$. In the monolayer, both CDWs gap part of the $K$ pockets and reduce the spin-polarized states at the Fermi level, from 93\% in the NS to 82\% (F-CDW) and 59\% (H-CDW), and with them the Ising protection against an in-plane field. In the bilayer, the undistorted 2H stacking restores inversion symmetry: every band is a Kramers doublet, no state at the Fermi level is spin polarized, and superconductivity is nearly Pauli limited.
The relaxed bilayer develops a different CDW in each layer, the F-CDW and the H-CDW, which breaks inversion symmetry, spin polarizes half of the states at the Fermi level, and sustains superconductivity up to the highest measured fields~\cite{Xi2016}.
Charge order, traditionally regarded as a competitor of superconductivity, can therefore enhance Ising superconductivity. This opens a route to more robust 2D superconductors for superconducting electronics and quantum technologies, in which a symmetry-breaking order is used to engineer the Ising protection.

\subsection*{Acknowledgements}
We thank Jose L. Lado for fruitful discussions.
This work was supported by the Research Council of Finland Project No. 369367 and the Finnish Centre of Excellence in Quantum Materials QMAT no.~374166.
We acknowledge the computational resources provided by the Aalto Science-IT project.

\bibliography{Literature}

\end{document}